\documentclass{article}
\usepackage{amsfonts}
\usepackage{amssymb}
\usepackage{amsmath}
\usepackage{amsthm}
\begin{document}

\title{\bf Living with strongly hyperbolic interacting ghosts}

\author{Alexey Golovnev\\
{\small \it Centre for Cosmology and Science Popularization (CCSP),}\\
{\small \it SGT University, Gurugram, Delhi-NCR, Haryana 122505, India}\\
{\small  agolovnev@yandex.ru} } 
\date{}

\maketitle

\begin{abstract}

In modifying the theory of gravity, as well as when trying to account for the cosmological data, we often encounter dynamical ghosts in our theoretical models. The common lore in theoretical physics pronounces its verdict that the ghosts are an absolute and deadly disaster. At the same time, some recent works do show that ghostful systems might be stable. Letting alone the issues of stability, I focus on yet another feature of the old sentence. Namely, not only it claims the instability, but also it says that the trouble is instantaneous, of no finite time scale. At the same time, many interacting ghostful systems do enjoy strongly hyperbolic equations, and therefore such violent chaos cannot be the case, at the classical level at least, despite the infinite-decay-rate assertion referring to a tree-level diagram. I will present my reasons to believe that, in many respects, the ghosts are perfectly all right in physical models. Predictability in classical theories can coexist with them peacefully, while the quantum misfortunes are rather about our methods of quantisation than the models themselves.

\end{abstract}

\section{Introduction}

A physical ghost is a propagating degree of freedom with negative kinetic energy. They are widely believed to be extremely problematic, almost like a death sentence for any Lorentz-invariant physical theory featuring them \cite{menace}. However, the cosmological data do sometimes tend to suggest that the Dark Energy equation of state parameter might be less than negative one, and the wish of using the phantom fields in theoretical cosmology \cite{wcanbe} is even older than the observational call for that. It would be very hard to realise such states of matter without employing a ghost.

The need for $w<-1$ might also come from compactified extra dimensions. Namely, it is easy to check that an extra dimension of a constant size with a quasi-de-Sitter expansion of the visible universe would require the equation of state parameter in the extra direction to be reaching the value of $-2$. Even though the no-go theorem for avoiding this conclusion \cite{nostextr} was challenged very soon \cite{maystextr}, it anyway seems to naturally provoke thinking in terms of ghosts very much.

On top of that, there are numerous purely theoretical ideas that lead us to ghosts, ranging from the doubtful attempts at quantising gravity to various modified gravity models. When considering higher curvature Lagrangians, or modified teleparallel gravities, or massive gravity beyond the very complicated dRGT potential, for a vast majority of realisations and frameworks the final word comes with finding a ghost in the spectrum. Isn't it like throwing the baby out with the bathwater?

Fortunately, a few years ago some novel works appeared \cite{vik1, vik} with clear interest towards using ghostful models in a controllable way. This line of research has been actively pursued with an undoubtful success till nowadays \cite{Vik1, Vik2}, and with some other groups having joined it \cite{Vero, Profumo}, including continuation of older investigations of a similar kind \cite{DamSm}. Moreover, the newly claimed ghost stability is not only about simple mechanical systems but it also applies to field theories \cite{VikF, Held2}. What is especially important in my view is that, based on hyperbolicity of the quadratic gravity \cite{Noakes, qgrhyp}, an undoubtedly ghostful one, it has been possible to perform numerical simulations in it \cite{Held}.

I approach this issue from a different angle. The papers mentioned above are mostly concerned with the questions of stability. I assume that, in the cosmological settings, the full-fledged notion of stability is not that important. We might well afford an eternally evolving universe without any mininal energy state in front of it, or even going to develop a cosmological singularity in the far future. However, the classical claims are more than that. They imply a total absence of control over time evolution whatsoever, at the level of ill-posedness of Cauchy problems, if to read them uncritically. I would like to show that, for very many ghostful systems with nontrivial interactions, such claims are simply wrong.

My point is that, if a dynamical system of classical fields obeys a strongly hyperbolic system of equations, then it enjoys a locally well-posed initial value problem. If there are interacting ghosts in it, then it might lack a global time evolution, for the development of singularities. However, due to hyperbolicity, it would rather be an infrared problem if any, not jeopardising our local-in-time handling of its dynamics. At the quantum level, there is an additional assumption we implicitly take when dealing with fields: we treat the one-particle excitations as asymptotic states of a quantum field theory. There is no justfication for it if the system at hand hasn't got any ground state, to start with.

\section{Classical fields or quantum particles?}

If there is anything close to reality in how we understand quantum physics, then gravity must be quantised, even if for merely explaining why, to a large extent, the gravitational spacetime geometry does indeed follow the actual distribution of visible (and not-so-visible) matter instead of telling us about a superposition of all the many-worlds versions of the Universe. However, a question remains as to what the quantum physics really is. I might disagree with Roger Penrose on the details of his views \cite{Penrose} but I definitely share the opinion that it is the quantum mechanics what needs modifications much more than gravity does. 

Actually, given the use of differential equations, there is nothing specifically quantum about quantum mechanics, all the way until we face the problematic question of measurements and the general issue of comparing it to experiments. One can then understand the framework as a deformation of the observables' algebra. Of course, the deformation is by far not unique, and despite all the restrictions coming from the need to get rid of infinities, it also applies to field theories. Therefore, even before considering the mathematical troubles of quantum field theory \cite{Ded}, we must realise its implicit choices and whether those are good for gravity and other potentially interesting models.

We do not often think about it much, but it is a foundational assumption we make in quantum field theory that the asymptotic states do behave like free particles; like the free quantum particles, to be precise. It {\it does not} follow from the basic structure of classical fields, and nevertheless we do construct the Hilbert spaces based on this hypothesis. This is, probably, the only justification for the common misnomer of "second quantisation".

Of course, the origin of this construction \cite{Fock} is in nothing but the observable reality, and there is no doubt that many free, or nearly free, quantum particles are seen in experiments, as well as there is no doubt in the enormous empirical success of the standard quantum field theory either, despite all its troubles. However, it does not mean that all other physical fields must follow the same path.

\subsection{A real real-valued field}

The central idea of Fock spaces in quantum field theory (QFT) is in the assumption of stability of one-particle states. For any interacting field theory, it immediately departs from its classical behaviour. There are no simple monochromatic waves among the solutions. Every would-be particle would actually be dispersed away by the non-linear terms in the field equations.

In this sense, it isn't correct to say that the tree-level diagrams give us the classical limit of an S-matrix since classically there is no scattering, for the absence of what to be scattered. Of course, an obvious exception to that are electromagnetic waves because those are represented by a free field theory in absence of matter. Otherwise, the small-amplitude limit of weakly interacting fields does propagate almost freely, and therefore the scattering construction can be understood classically, as an approximation, as long as the in- and out-states are not literally taken as the infinite-time limits.

For a theory with a proper ground state, the usual QFT construction deforms its classical asymptotic behaviour by only a small correction of removing the slow evolution of a wave. As long as the wavelength is not too large, the interaction term is small enough for being neglected, locally in time. Ironically, this is precisely what makes the ghostful models, and any other model without the ground state, ultraviolet-safe when hyperbolic.

Let me first illustrate a normal classical field behaviour, for the corresponding time scales are just the same, irrespective of the signs of energy. I assume the standard $\phi^4$-model, though a massless one,
\begin{equation}
\label{afield}
S = \int \left(\frac12 (\partial_{\mu}\phi)\partial^{\mu}\phi - \frac14 \phi^4\right) dt d{\overrightarrow x}
\end{equation}
with the mostly-minus signature and the equation of motion
\begin{equation}
\label{feom}
\square\phi + \phi^3 =0, \qquad \square\phi\equiv\ddot{\phi} - \bigtriangleup\phi.
\end{equation}
An attempt of describing a particle leads us to considering a function
\begin{equation}
\label{0ord}
\bar\phi = \epsilon\cdot \cos (k_{\mu} x^{\mu})
\end{equation}
with some frequency $\omega\equiv k_0 = \pm\sqrt{{\overrightarrow k}^2}$ and a small amplitude $\epsilon$. As long as $\epsilon $ is small indeed, while $\omega $ is not, the $\phi^3$ term is relatively small, and we can do perturbation theory. Of course, all the spatial gradients will only be along the vector $\overrightarrow k$ as long as we totally neglect possible contributions of other types of waves.

The initial approximation (\ref{0ord}) serves as a $-{\bar\phi}^3$ source for the correction $\delta\phi$ with $\phi \approx \bar\phi + \delta\phi$. The most elementary general rule for linear equations, known in the shape of Duhamel principle for evolution equations, says that it is enough to find one solution with the source and add an arbitrary solution of the homogeneous equation to it. Using $\cos^3 \alpha = \frac14 \left(3\cos \alpha + \cos 3\alpha \right)$, we easily get
\begin{equation}
\label{1ord}
\delta\phi = -\frac{\epsilon^3}{24\omega}t\cdot  \left(\vphantom{\frac12} 9 \sin (k_{\mu} x^{\mu}) + \sin (3k_{\mu} x^{\mu}) \right)\ + \ \mathrm{free\ waves}.
\end{equation}
Let us omit the arbitrary "free waves" part. Note that $\delta\phi(0, {\overrightarrow x})=0$ then. At the same time, if we wanted to also have $\dot\phi(0, {\overrightarrow x})=0$, so that the formula (\ref{0ord}) be a full-fledged initial condition and the Duhamel recipe realised, it would be possible by combining it with the free waves of frequences $\pm\omega$ and $\pm 3\omega$.

For the next order, we can approximate the change in $ \phi^3 $ by $3{\bar\phi}^2 \delta\phi$, so that
$$\square\delta^{(2)}\phi = -3\bar\phi^2 \delta\phi=  \frac{\epsilon^5}{32\omega}t \cdot  \left(\vphantom{\frac12} 10 \sin (k_{\mu} x^{\mu}) +11  \sin (3k_{\mu} x^{\mu})  + \sin (5k_{\mu} x^{\mu})\right),$$
and hence
\begin{multline}
\label{2ord}
\delta^{(2)}\phi =  \frac{\epsilon^5}{128\omega^2}\left( 10 \left(\frac{t}{\omega}\sin (k_{\mu} x^{\mu})- t^2\cos(k_{\mu}x^{\mu})\right) \right.\\
\left. +\frac{11}{3} \left(\frac{t}{3\omega}\sin (3k_{\mu} x^{\mu})- t^2\cos(3k_{\mu}x^{\mu})\right) +\frac15 \left(\frac{t}{5\omega}\sin (5k_{\mu} x^{\mu})- t^2\cos(5k_{\mu}x^{\mu})\right)\right),
\end{multline}
with the same comments as to the previous order (\ref{1ord}).

In order to estimate the energy behaviour in the first nontrivial order, note that in the $3\omega$-waves we have approximately
$$ -\frac{\epsilon^3}{24\omega}t\cdot  \sin (3k_{\mu} x^{\mu}) \quad \mathrm{with\ the \ energy} \quad {}\propto \left(3\omega \cdot\frac{\epsilon^3}{24\omega}t\right)^2 = \frac{\epsilon^6}{64}t^2$$
slowly growing in time. The $\omega$-waves can be approximated for our purposes by
$$ \left( \epsilon -  \frac{10\epsilon^5}{128\omega^2}t^2  \right)\cdot  \cos (k_{\mu} x^{\mu})  -\frac{3\epsilon^3}{8\omega}t\cdot  \sin (k_{\mu} x^{\mu}) $$
with the energy
$$\left( \omega\epsilon -  \frac{10\epsilon^5}{128\omega}t^2  \right)^2 + \left(\frac{3\epsilon^3}{8}t \right)^2 \approx \omega^2 \epsilon^2 - \frac{\epsilon^6}{64}t^2.$$
In these formulae, I did not differentiate the amplitudes, so that they are valid in the ultraviolet (UV) $\omega\to\infty$ limit only, though one can check that the lower in $\omega $ terms in these expressions are anyway constant in time. There is no considerable energy growth in other frequences at this order either, while the $\epsilon^6$-contribution to the potential energy, $V=\frac14 \phi^4$, equal to ${\bar\phi}^3\delta\phi$, averages to zero in space. Therefore, we see how the energy goes away from the initial mode in order to source the newborn ones.

Note that the leading order of the energy decrease in the main mode does not depend on its frequency, though the rate of changing for the amplitude itself is smaller for higher frequences. The higher corrections, giving birth to the new modes of ever higher frequences, get even more suppressed with the growth of $\omega$. What we have discussed was the disappearance of free waves with time in a healthy and stable classical field theory. However, the very time scales do not depend on whether the potential energy has got any minumum or not, and in many respects it also applies to possible influence from other fields, including the ghostly ones. The higher frequency modes are generically more stable \cite{VikF}.

The global stability, of course, depends on the positivity of energy for the field (\ref{afield}). In particular, in the deep infrared (IR), a spatially homogeneous field satisfies an equation
\begin{equation}
\label{homf}
\ddot\phi + \phi^3 =0.
\end{equation}
Having found its first integral, $\frac12 {\dot\phi}^2 + \frac14 \phi^4 = \mathrm{const}$, one can easily derive the bounded solution in terms of the lemniscate sine, a globally stable motion due to the positive-definite energy.

\subsection{A complex-valued toy equation}

Locally, the UV consideration above does not depend on any stability requirements. In particular, we can consider the equation (\ref{feom}) for a complex-valued function $\phi$. It corresponds to the Lagrangian (\ref{afield}) with no complex conjugation inside. In other words, it is a field with a complex-valued Lagrangian, and a complex-valued conserved energy, not bounded in any direction on the complex plane, neither in its kinetic nor in its potential parts.

Instead of the wave (\ref{0ord}), we take now $\bar\phi = \epsilon \cdot e^{ik_{\mu}x^{\mu}}$ and find, to the $\epsilon^5$ order
$$\phi^{(2)} =  \epsilon \cdot e^{ik_{\mu}x^{\mu}} \ + \ \frac{i\epsilon^3}{6\omega}t \cdot e^{3ik_{\mu}x^{\mu}}\ -\  \frac{\epsilon^5}{40\omega^2}\left(t^2 + \frac{i}{5\omega}t \right)\cdot e^{5ik_{\mu}x^{\mu}}\ +\ \ldots   $$
Note that the corresponding time scales are practically the same as in the real-field case, even though there is nothing to check about the energy conservation, since the complex-valued energy of each and every term is zero on average over the space.

We could have found the second correction in a more accurate manner by taking the right hand side for the $\square\delta^{(2)}\phi$ equation as $-\left((\phi^{(1)})^3 - (\phi^{(0)})^3 \right)$ exactly. Then, on top of the $5\omega$-term, it would have had the $7\omega$ and $9\omega$ ones, with extra factors of $\frac{\epsilon^2}{\omega}$ and  $\frac{\epsilon^4}{\omega^2}$ respectively. The whole series can be built inductively as
$$\square\delta^{(n+1)}\phi = -\left((\phi^{(n)})^3 - (\phi^{(n-1)})^3 \right), \qquad \phi^{(n+1)} = \phi^{(n)} + \delta^{(n+1)}\phi.$$
With small $\epsilon$ and large $\omega$, it converges in a small but finite interval of time.

Usually, it is claimed that ghostful theories are problematic in the UV. As we have seen, it is not the case. A strongly hyperbolic system does not need any energy condition for the local well-posedness of its Cauchy problem, and its UV regime does in general behave nicer than the IR one.

Note though that the global aspects of time evolution are different. In the case of a real field with positive energy above, the spatially homogeneous dynamics, with all the beauty of elliptic integrals behind, was just a boring constant-velocity motion along a Bernoulli lemniscate. In the complex case, the equation (\ref{homf}) has also got a singular solution of
\begin{equation}
\label{singcompl}
\phi(t)=\pm\frac{i\sqrt{2}}{t-t_0}.
\end{equation}
The energy of this motion (\ref{singcompl}) is always equal to zero, with the negative kinetic part of it compensating for the positive potential one.

\section{Classical ghostly evolution}

Suppose now that we have got a strongly hyperbolic real field with the equation of motion
$$\square\phi + V^{\prime}=0$$
where the symbol $V^{\prime}$ does not need to be a derivative of its potential and might also depend on other fields. If we define the norm as
\begin{equation}
\label{norm}
\|\phi ({\overrightarrow x})\|^2(t) = \frac12 \int \left({\dot\phi}^2 + \left({{\overrightarrow\partial}\phi}\right)^2 \right) d{\overrightarrow x},
\end{equation}
then its time derivative can easily be found as
\begin{equation}
\label{normder}
\frac{d}{dt} \|\phi\|^2 = \int \left({\ddot\phi} - \bigtriangleup\phi \right) {\dot\phi} \ d{\overrightarrow x}= -\int {\dot\phi}  V^{\prime}(\phi) \ d{\overrightarrow x}.
\end{equation}
If $V$ was just its potential energy density, then it is nothing but the energy conservation. Otherwise, we see that the free-field part of energy changes according to the work of external forces acting on it.

It does not matter whether the force comes from ghosts or from normal fields. This effect does not directly depend on the wavelength. As a very rough estimate, using that $|ab|\leqslant a^2 + b^2$, one can find
\begin{equation}
\label{roest}
\left| \frac{d}{dt} \|\phi\|^2 \right| \leqslant \int |{\dot\phi}| \cdot |  V^{\prime}(\phi)| \ d{\overrightarrow x} \leqslant \int \left( {\dot\phi}^2 + {V^{\prime}}^2 \right)  \ d{\overrightarrow x} \leqslant 2\|\phi\|^2 + \int {V^{\prime}}^2 \ d{\overrightarrow x} 
\end{equation}
to see that the rate of change is guaranteed to be finite under very general conditions.

In order to explicitly have an interacting ghostful system, consider an action
\begin{equation}
\label{twof}
S = \int \left(\frac12 (\partial_{\mu}\phi)\partial^{\mu}\phi - \frac12 (\partial_{\mu}\psi)\partial^{\mu}\psi  - V(\phi, \psi)\right) dt d{\overrightarrow x}
\end{equation}
with the equations
\begin{equation}
\label{twom}
\square\phi + V_{\phi} =0, \qquad \square\psi - V_{\psi} =0
\end{equation}
where $V_{\phi} \equiv \frac{\partial V}{\partial\phi}$ and $V_{\psi} \equiv \frac{\partial V}{\partial\psi}$. Obviously \cite{VikF}, the equations are different from the case of both fields not being ghosts by only the relative signs of the $V_{\phi}$ and $V_{\psi}$ terms, no change to the principal symbol of the equations.

It must already tell us that no immediate catastrophe is to be expected. And indeed, we can generalise the notion (\ref{norm}) of a positive-definite norm,
\begin{equation}
\label{ghnorm}
\|(\phi,\psi)\|^2(t) = \frac12\int \left({\dot\phi}^2 + \left({{\overrightarrow\partial}\phi}\right)^2 + {\dot\psi}^2 + \left({{\overrightarrow\partial}\psi}\right)^2 + 2|V| \right) d{\overrightarrow x}.
\end{equation}
It is {\it not} the energy, and it is {\it not} conserved. However, analogous to the single field case (\ref{normder}), we see
\begin{equation*}
\frac{d}{dt} \|(\phi,\psi)\|^2 = \int \left(\left({\ddot\phi} - \bigtriangleup\phi \right) {\dot\phi} +\left({\ddot\phi} - \bigtriangleup\psi \right) {\dot\psi}  \pm\left( {\dot\psi}  V_{\phi} +  {\dot\psi}  V_{\psi}\right)\right) \ d{\overrightarrow x},
\end{equation*}
or more precisely and on-shell (\ref{twom}):
\begin{equation}
\label{ghnormder}
\frac{d}{dt} \|(\phi,\psi)\|^2 =
2\int\limits_{V>0}  {\dot\psi}  V_{\psi}\ d{\overrightarrow x} -2\int\limits_{V<0}   {\dot\phi}  V_{\phi}\ d{\overrightarrow x}
\end{equation}
where I have assumed that $V$ is smooth enough and the set of $V=0$ is of measure zero. What we see is nothing more special than just some standard work done by forces.

The local well-posedness of the dynamical system (\ref{twof}) is clear. Globally, it does not need to be the case. Let us however consider a case of strictly bounded forces:
$$\exists M>0: \quad |V_{\phi}|<M \quad \mathrm{and}\quad |V_{\psi}|<M\quad \forall \phi,\psi.$$
We also assume that the initial conditions, $\phi,\ \dot\phi,\ \psi,\ \dot\psi$ at $t=0$, are localised in a ball of radius $L$, so that the volume of $\mathrm{supp} (\phi (\overrightarrow x))\cup\mathrm{supp} (\psi (\overrightarrow x))$ for infinitesimal times is not greater than ${\mathcal V}_d L^d$ where ${\mathcal V}_d$ is the volume of a unit ball in $d$ spatial dimensions of the $(1+d)$-spacetime. Given the characteristics of the wave equations, at later times of around $T>0$ the supports will lie in a ball of $L+T$ radius.

Given the assumptions above, the very rough estimate (\ref{roest}) applied to the expression (\ref{ghnormder}) yields
\begin{equation}
\label{exists}
\left| \frac{d}{dt} \|(\phi,\psi)\|^2 \right| \leqslant  4 \|(\phi,\psi)\|^2 + 2{\mathcal V}_d (L+t)^d M^2, \qquad \forall t\geqslant 0.
\end{equation}
Therefore, the possible growth of $\|(\phi,\psi)\|^2$ is bounded from above by a function of time $Ce^{4t}$ at large times. Any blowup of infinite norm (\ref{ghnorm}) might only be expected at $t\to\infty$. The finiteness of $L$ was assumed for simplicity, using the finite speed of propagation, though it is not essential, while the finiteness of $M$ {\it is} essential for the argument (because of IR behaviour). The potentials $V$ with uniformly bounded first derivatives might rightfully feel pretty contrived. However, my aim was in a mere demonstration that, as a matter of principle, even a global well-posedness might be available in ghostful models.

Another angle to look at all this, maybe more familiar for those who work in numerical relativity, is to write the system of equations (\ref{twom}) as a first-order one. We have to introduce new variables
$$v^{\phi}= \dot\phi, \qquad p^{\phi}_i=\partial_i \phi, \qquad v^{\psi}= \dot\psi, \qquad p^{\psi}_i=\partial_i \psi$$
to get the result of
$$\partial_t \left(
\begin{matrix}
\phi \\ v^{\phi} \\ p^{\phi}_i
\end{matrix}
\right) = \left(
\begin{matrix}
0 & 0 & 0 \\ 0 & 0 & \partial_j \\ 0 & \partial_i & 0
\end{matrix}
\right)  \left(
\begin{matrix}
\phi \\ v^{\phi} \\ p^{\phi}_j
\end{matrix}
\right) + \left(
\begin{matrix}
v^{\phi} \\ -V_{\phi} \\ 0
\end{matrix}
\right)$$
$$\partial_t \left(
\begin{matrix}
\psi \\ v^{\psi} \\ p^{\psi}_i
\end{matrix}
\right) = \left(
\begin{matrix}
0 & 0 & 0 \\ 0 & 0 & \partial_j \\ 0 & \partial_i & 0
\end{matrix}
\right)  \left(
\begin{matrix}
\psi \\ v^{\psi} \\ p^{\psi}_j
\end{matrix}
\right) + \left(
\begin{matrix}
v^{\psi} \\ V_{\psi} \\ 0
\end{matrix}
\right)$$
which is strongly hyperbolic. This is all what we need for a local well-posedness.

Actually, if we ever manage to meaningfully reproduce such properties in the quantum realm, then a ghostful QFT will also be absolutely all right and well-posed, at least locally in time. Indeed, some half a century ago, Tosio Kato considered equations \cite{Kato, Kato2} of the form
$$a_0 (t,x,u) \frac{\partial u}{\partial t} = a_i(t,x,u) \frac{\partial u}{\partial x^i} + f(t,x,u)$$
with the functions taking values in a Hilbert space, bounded operators $a_i$ being symmetric and $a_0$ uniformly positive definite, and the functional dependences belonging to what he called uniformly local Sobolev spaces. Roughly speaking, the latter property, obviously motivated by the finite propagation speed, means finiteness of suprema of Sobolev-defining integrals taken over all unit balls instead of the whole space at once. Under some natural assumptions, he was able to prove an existence theorem for the Cauchy problem in the full space and over a finite interval of time \cite{Kato}.

\section{Who ordered a Feynman diagram?}

When discussing quantum ghost fields, many people would say that those violate unitarity. This is wrong and unfair to the ghosts. What happens is that, wishing to have a vacuum as a ground state, they define the quantum ghost field with the wrong choice of statistics, such that the Hamiltonian is then positive definite; and this is what violates unitarity. In other words, it is not about the fields themselves, but rather about trying to give them properties which are quite opposite to what they have ever had. The best papers on the subject \cite{menace} do explicitly acknowledge that.

Another option is that the "vacuum" is unstable. And then a new problem comes \cite{menace}. One can give birth to a couple of normal particles with vanishing total momentum, and a similar couple of ghosts with the negative energy precisely compensating for the positive energy of the other guys, all that being spontaneously born from vacuum with no conservation laws violated. One could look at this process from any other inertial frame, and it would look different there. However, the new observed shape could have also been just yet another decay in the initial frame. Hence, for the full amplitude in any Lorentz-invariant theory, we get an integral over the Lorentz group, which is an insurmountable infinity. Their conclusion \cite{menace} is that of an infinite decay rate of the would-be vacuum.

A very surprising fact is that this conclusion comes from a tree-level Feynman diagram \cite{menace}, and we have just seen that there is nothing of this sort in the classical theory. What is going on? The point is that there is no reason for why any Feynman diagram should really work. It is not about the poor level of mathematical rigour in QFT, it is about the very framework. We use the diagrams for calculating the S-matrix, in terms of the stable asymptotic one-particle states. And there is nothing stable in a ghostful theory. The classical system is in a non-trivial eternal motion, while we have allowed for its quantum version to go from nowhere to the infinite phase space volume of one-particle states, and to never come back from there. The stabilisation of particles was a mild modification for the normal field theories, while it makes a radical change and creates the problem with ghosts.

Of course, we can normally calculate the decay rate of an unstable particle in this way by refererring to the optical theorem and cutting a diagram. However, even excusing us for not having the intermediate propagator there, this very process of getting the imaginary term in the Breit-Wigner formula does rely upon the normal asymptotic out-states for the decay products. It is not what we are supposed to have in a ghostful theory. Analogously, a nonperturbative vacuum-decay calculation would require the unavailable true vacuum and a barrier to tunnel through.

My conclusion is that a ghostful QFT {\it cannot} go in terms of the usual Fock spaces. The main trouble is model-independent. If, by any chance, we get a non-vanishing differential cross section for particle production out of vacuum, it must come with the infinite integral over the Lorentz group. Of course, there must also be other options, not only $2+2$, but other decays, like $2$ normal particles and $4$ ghosts in the outcome. However, hoping for them to compensate each other would mean that states with different numbers of excitations are not orthogonal to each other, anyway speaking against the standard construction. Note also that sometimes people argue for the same infinite decay rate without any explicitly quantum assumption, by employing an infinite entropy available \cite{Woodard}. It is unclear why the notion of entropy should make any sense, unless we really go for a similar particle-based picture.

For quantum ghostful field theories, one should explore other quantisation methods that would allow us to deal with an eternally evolving system without any distinguished reference state. For example, it might be interesting to try the polymer quantisation of Loop Quantum Gravity. They can quantise the bosonic string in any spacetime dimension with no anomalies \cite{Thomas}. This is achieved by using discontinuous representations, so that there are no usual particle states in the model at all, making it hard to even think of the classical limit in its standard form. Unfortunately, I am not aware of any other application of such methods to otherwise anomalous quantum field theories.

Let me stress it once more. The standard QFT with all its Fock spaces is a very successful framework, even if with the bad mathematical troubles \cite{Ded} (and beauties, too), let alone the general interpretational issues of quantum physics. Its asymptotic states are based on observations, and particle physics is truly about particles. Moreover, the roles often played by anomalies confirm the correctness of approach, from impossibility of a preserved  global symmetry explaining the neutral pion decay \cite{Adler, BellJ} to the structure of gauge anomaly cancellation in the Standard Model of Particle Physics. Still, the other parts of physics might perfectly have their own rules.

\section{Conclusions}

The issues of ghostful field theories are being actively discussed nowadays. On one hand, it seems that we really need them. On the other hand, there are very strong claims against them. And indeed, without a ground state, we do not have any guarantee of global stability. At the same time, many ghostful theories can be perfectly predictable, with a well-posed Cauchy problem, at least at the classical level, contrary to what many experts in QFT would say.

Given the good classical behaviour, it is very much of a surprise that even a tree level diagram does yield a very robust infinity for the vacuum decay rate. And this is a model-independent result, based only on a hypothesis of the usual asymptotic one-particle states. In my opinion, for having a ghostful QFT we must abandon the notion of particles and Fock spaces. With admittedly a very radical flavour of it, it might be the right way to go towards quantum gravity.

\end{document}